\documentclass[journal]{IEEEtran}
\usepackage{cite}
\usepackage{amsmath,amssymb,amsfonts,mathtools,amsthm}
\usepackage{graphicx}
\usepackage{bm}
\usepackage{subcaption}
\usepackage{stfloats}
\fnbelowfloat
\usepackage{xcolor}
\usepackage[acronym,shortcuts]{glossaries}
\usepackage[hidelinks]{hyperref}
\usepackage{orcidlink}
\usepackage{algorithm}
\usepackage{algpseudocode}
\DeclareCaptionLabelSeparator{spcolon}{\ :\ }
\usepackage{cleveref}

\newacronym{OTAC}{OTAC}{over-the-air computing}
\newacronym{ICC}{ICC}{integrated communication and computing}
\newacronym{Q-ICC}{Q-ICC}{quadrature integrated communication and computing}
\newacronym{PD}{PD}{power-domain}
\newacronym{TD}{TD}{time-division}
\newacronym{Q-OTAC}{Q-OTAC}{quadrature over-the-air computing}
\newacronym{IQ}{IQ}{in-phase and quadrature}
\newacronym{ED}{ED}{edge device}
\newacronym{AP}{AP}{access point}
\newacronym{PAM}{PAM}{pulse amplitude modulation}
\newacronym{QAM}{QAM}{quadrature amplitude modulation}
\newacronym{QPSK}{QPSK}{quadrature phase-shift keying}
\newacronym{MMSE}{MMSE}{minimum mean square error}
\newacronym{MSE}{MSE}{mean square error}
\newacronym{NMSE}{NMSE}{normalized mean square error}
\newacronym{BER}{BER}{bit error rate}
\newacronym{SNR}{SNR}{signal-to-noise ratio}
\newacronym{SINR}{SINR}{signal-to-interference-plus-noise ratio}
\newacronym{SIR}{SIR}{signal-to-interference ratio}
\newacronym{SIC}{SIC}{successive interference cancellation}
\newacronym{soft-IC}{soft-IC}{soft interference cancellation}
\newacronym{GaBP}{GaBP}{Gaussian belief propagation}
\newacronym{WL}{WL}{widely linear}
\newacronym{CSI}{CSI}{channel state information}
\newacronym{AWGN}{AWGN}{additive white Gaussian noise}
\newacronym{6G}{6G}{sixth generation}
\newacronym{NOMA}{NOMA}{non-orthogonal multiple access}
\newacronym{AI}{AI}{artificial intelligence}
\newacronym{ML}{ML}{machine learning}
\newacronym{IoT}{IoT}{Internet-of-Things}
\newacronym{CSIT}{CSIT}{channel state information at the transmitter}
\newacronym{i.i.d.}{i.i.d.}{independent and identically distributed}

\usepackage{etoolbox}
\newcommand{\refFontSize}{7.91pt}
\newcommand{\refLineSkip}{9.5pt}
\newcommand{\refItemSep}{0pt}
\patchcmd{\thebibliography}{\footnotesize}{\fontsize{\refFontSize}{\refLineSkip}\selectfont}{}{\typeout{WARNING: reference font patch failed}}
\patchcmd{\thebibliography}{\itemsep \IEEEbibitemsep}{\itemsep \refItemSep}{}{\typeout{WARNING: reference itemsep patch failed}}

\newcommand{\rev}[1]{\textcolor{blue}{#1}}
\begin{document}
\bstctlcite{IEEEexample:BSTcontrol}

\title{Integrated Communication and Computing \\ via In-Phase and Quadrature Multiplexing}

\markboth{}{}

\author{Hyeon Seok Rou\,\orcidlink{0000-0003-3483-7629},~\IEEEmembership{Member,~IEEE}, and Junil Choi\,\orcidlink{0000-0002-9862-9020},~\IEEEmembership{Senior Member,~IEEE}
\thanks{Hyeon Seok Rou and Junil Choi are with the School of Electrical Engineering, Korea Advanced Institute of Science and Technology (KAIST), Daejeon 34141, Republic of Korea (e-mails: [erichsrou, junil]@kaist.ac.kr).}
\thanks{This work was supported by the Brain Pool Program through the National Research Foundation of Korea (NRF) funded by the Ministry of Science and ICT (RS-2026-25554083).}
\vspace{-2.5ex}}
\maketitle

\begin{abstract}
In this letter, we propose \textit{\ac{Q-ICC}}, a novel uplink scheme in which each \ac{ED} multiplexes its communications and computing data separately onto the in-phase and quadrature components of a single complex transmit symbol, such that the \ac{AP} is able to jointly detect the individual data streams and compute the global \ac{OTAC} target function within a single channel use.
It is shown that the proposed \ac{Q-ICC} attains the data performance of a data-only \ac{QAM} uplink and the computing performance of \ac{Q-OTAC}, unlike the \ac{PD}-\acs{ICC} scheme, whose superposition of the two symbols onto the same signal dimension leads to error floors.
Simulation results validate that the proposed scheme outperforms the existing \acs{ICC} baselines in computing accuracy at equal energy, data rate and computation rate, even under a low-complexity receiver structure based on \ac{WL} processing and soft data cancellation.
\end{abstract}

\begin{IEEEkeywords}
Integrated communication and computing (ICC), over-the-air computing, in-phase and quadrature (IQ), widely linear (WL), soft interference cancellation (soft-IC).
\end{IEEEkeywords}

\glsresetall

%%%%%%%%%%%%%%%%%%%%%%%%%%%%%%%%%%%%%%%%
%%%% Section I
%%%%%%%%%%%%%%%%%%%%%%%%%%%%%%%%%%%%%%%%
\section{Introduction}

The growing role of \ac{AI} and \ac{ML} at the network edge, together with low-latency and energy-efficient applications such as autonomous drone networks, industrial automation, and massive \ac{IoT} deployments \cite{ITUR_M2160-2023_Framework}, has recently made the convergence of wireless networks and distributed computing an important topic in \ac{6G} research \cite{Liu_COMST2026_Integrated,ETSI_GRISC005-2026_Integration}.

This focus has drawn particular attention to \ac{OTAC}, also referred to as AirComp, in which the superposition property of the wireless multiple-access channel is exploited to compute a function of the \ac{ED} data directly at the physical layer \cite{Sahin_COMST2023_Survey,Zhu_WCM2021_Over}.
In addition, since practical networks must also deliver the communications data of the same devices, the \ac{ICC} paradigm has emerged to support both functionalities over the same radio resources \cite{Frey_TIT2025_Simultaneous,Ranasinghe_TWC2026_Flexible}.
%, and has been further extended with the sensing functionality toward \ac{ISCC} \cite{Wen_COMST2025_Survey,ETSI_GRISC005-2026_Integration}.

In this context, when \ac{ICC} is to be realized without allocating separate channel uses or subcarriers to the two functions in order to maintain high spectral efficiency, its main challenge lies in the design of a transmit signal that carries both the computing and communications streams, and of a corresponding receiver that recovers the two streams accurately despite their coupled mutual interference.

To this end, most \ac{ICC} schemes in the literature multiplex the two functionalities in the power domain, in a manner resembling \ac{NOMA}, such that each \ac{ED} superposes its computing symbol onto its data symbol.
The data symbols and the computing function are then recovered under their mutual interference, either by receivers with interference cancellation and iterative detection \cite{Ranasinghe_TWC2026_Flexible}, or via transmit power control and precoding \cite{Zheng_TWC2023_Semi,Mai_TWC2024_Integrated,Ranasinghe_arXiv2025_Dirty}.

A limitation of the power-domain approach, however, is that the computing and data symbols of an \ac{ED} reach the \ac{AP} through the same channel vector.
The spatial degrees of freedom at the multi-antenna \ac{AP} can therefore separate the \acp{ED}, but not the two functionalities of each \ac{ED}, whose data remain exposed to its own computing signal, and vice versa.
In addition, transmit-side designs require channel-dependent processing at the \acp{ED}, and hence \ac{CSIT}, which incurs overhead and latency and is often unavailable in practice.

In light of the above, we propose a novel \ac{ICC} scheme that supports both functionalities with a single complex symbol per \ac{ED} and channel use, without the need for \ac{CSIT} at the \acp{ED}, or iterative detection or joint precoding design at the \ac{AP}.
The proposed scheme, referred to as \textit{\ac{Q-ICC}}, multiplexes the real-valued data and computing symbols of each \ac{ED} onto the in-phase and quadrature components of its transmit symbol, respectively, motivated by \cite{Rou_ICASSP2026_Quadrature}, in which the \ac{IQ} components were shown to carry two independent \ac{OTAC} streams that a multi-antenna \ac{AP} can separate by \ac{WL} processing.
In contrast to \ac{PD}-\ac{ICC}, where the computing symbol and the data component of each \ac{ED} occupy the same real dimension and thus leave error floors, the two streams of \ac{Q-ICC} reach the \ac{AP} through distinct real-valued channel components, such that \ac{WL} processing separates them without error floors.
%
%To the best of our knowledge, this is the first \ac{ICC} scheme in which the computing and communication streams of each \ac{ED} are multiplexed over the in-phase and quadrature components of its transmit symbol.

\begin{figure*}[t]
\vspace{-1ex}
\centering
\begin{subfigure}{0.32\textwidth}
\centering
\includegraphics[width=\linewidth,height=0.6375\linewidth]{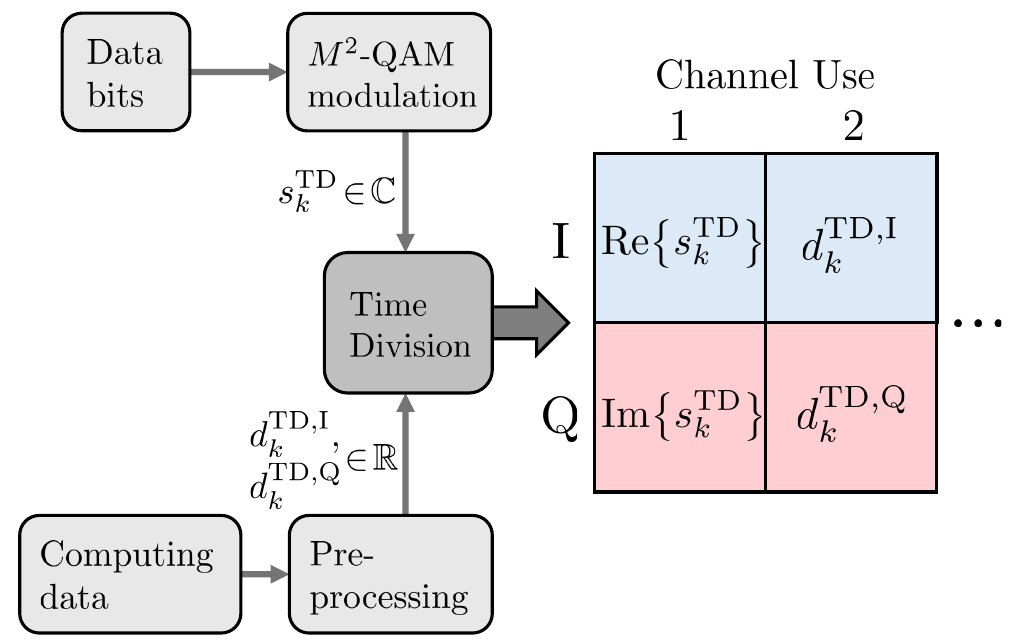}
\caption{\acs{TD}-\acs{ICC}, as in \eqref{eq:td_all}.}
\label{fig:scheme_td}
\end{subfigure}
\hfill
\begin{subfigure}{0.32\textwidth}
\centering
\includegraphics[width=\linewidth,height=0.6375\linewidth]{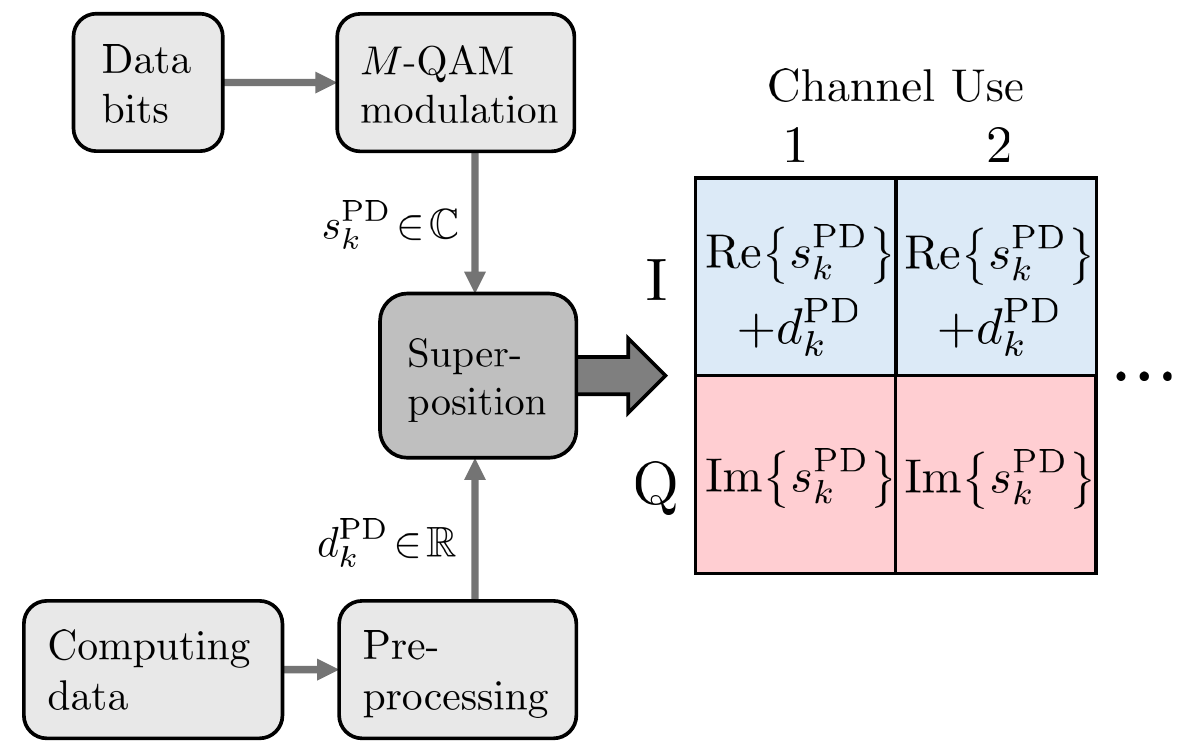}
\caption{\acs{PD}-\acs{ICC}, as in \eqref{eq:pd}.}
\label{fig:scheme_pd}
\end{subfigure}
\hfill
\begin{subfigure}{0.32\textwidth}
\centering
\includegraphics[width=\linewidth,height=0.6375\linewidth]{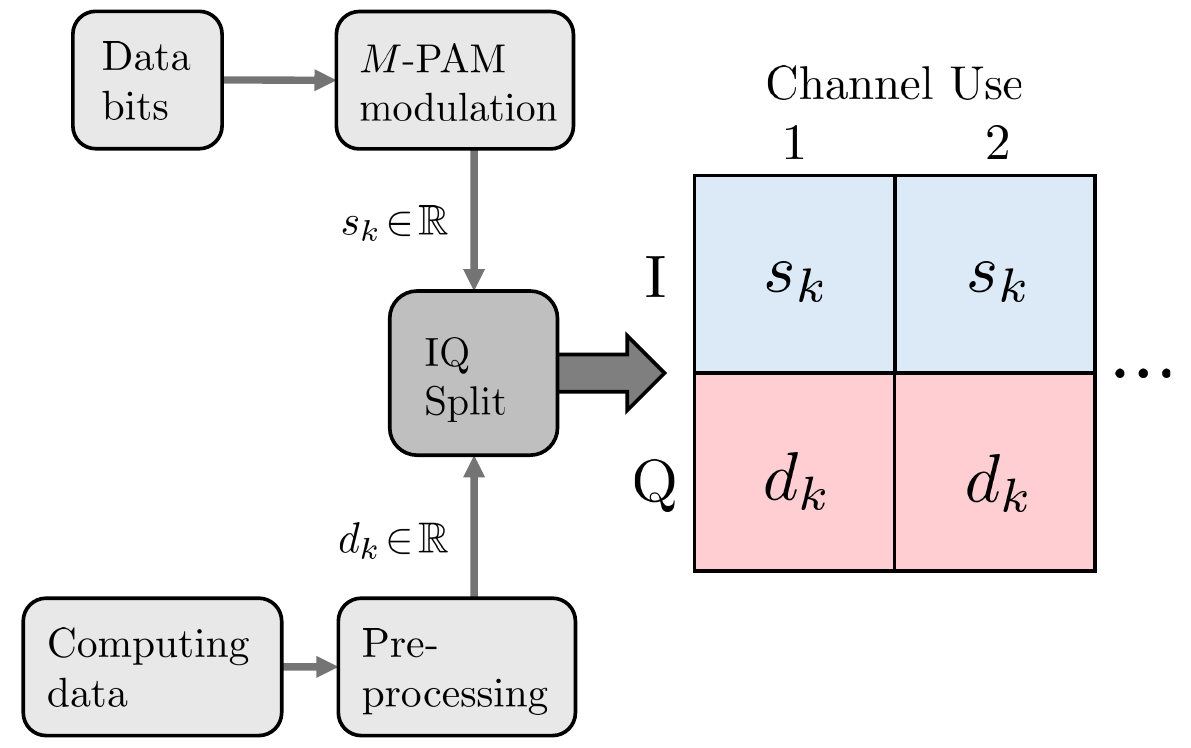}
\caption{Proposed \acs{Q-ICC}, as in \eqref{eq:qicc}.}
\label{fig:scheme_qicc}
\end{subfigure}
\vspace{-0.5ex}
\caption{Illustration of the transmit symbol of each \acs{ED} under the considered \acs{ICC} schemes (the corresponding power allocations via $\alpha$ are not shown for clarity): (a) \acs{TD}-\acs{ICC}, where a data symbol and two computing symbols occupy two consecutive channel uses, (b) \acs{PD}-\acs{ICC}, where the computing symbol is superposed onto the complex data symbol, and (c) the proposed \acs{Q-ICC}, where the data and computing symbols are carried on the in-phase and quadrature components of a single symbol, respectively.}
\label{fig:schemes}
\vspace{-2.25ex}
\end{figure*}

The contributions of this letter are summarized as follows: \vspace{-0.5ex}
\begin{itemize}
\item the \ac{Q-ICC} transmitter design and a corresponding receiver based on \ac{WL} \ac{MMSE} detection and \ac{soft-IC} are proposed; 
\item the analysis of the \ac{Q-ICC} data stream against a \acs{QAM} uplink, and its computing stream against quadrature \ac{OTAC} (\acs{Q-OTAC}) \cite{Rou_ICASSP2026_Quadrature}, as orthogonal baselines, is provided;
\item the closed-form computing gain of the \ac{Q-ICC}-enabled \ac{soft-IC} and the structural error floors of \ac{PD}-\ac{ICC} under symbol-level detection are derived; 
\item a symbol-level comparison is provided against \ac{PD}-\ac{ICC} and a rate-matched \ac{TD}-\ac{ICC} baseline at equal energy, data rate, and computation rate, demonstrating the gains of the proposed approach.
\end{itemize}

%%%%%%%%%%%%%%%%%%%%%%%%%%%%%%%%%%%%%%%%
%%%% Section II
%%%%%%%%%%%%%%%%%%%%%%%%%%%%%%%%%%%%%%%%

\vspace{1ex}
\section{System Model and Baseline ICC Schemes}
\label{sec:system_model}
\vspace{1ex}

Consider an uplink scenario with $K$ single-antenna \acfp{ED} and a single \acf{AP} equipped with $N$ receive antennas, where the quasi-static channel between the $k$-th \ac{ED} and the \ac{AP} is denoted by $\mathbf{h}_k \in \mathbb{C}^{N \times 1}$, with $k \in \{1, \ldots, K\}$.
Then, the received signal vector $\mathbf{y} \in \mathbb{C}^{N \times 1}$ at the \ac{AP} under perfect synchronization is given by
\begin{equation}
\mathbf{y} = \sum_{k=1}^{K} \mathbf{h}_k x_k + \mathbf{w} = \mathbf{H}\mathbf{x} + \mathbf{w} \in \mathbb{C}^{N \times 1},
\label{eq:rx}
\end{equation}
where $\mathbf{H} = [\mathbf{h}_1,\ldots,\mathbf{h}_K] \in \mathbb{C}^{N \times K}$ is the concatenated channel matrix, $\mathbf{x} = [x_1,\ldots,x_K]^\mathsf{T} \in \mathbb{C}^{K \times 1}$ collects the transmit symbols of the \acp{ED}, and $\mathbf{w} \sim \mathcal{CN}(\mathbf{0}, \sigma_w^2\mathbf{I})$ is the \ac{AWGN} vector.
It is assumed that the feedback link between the \ac{AP} and the \acp{ED} is unavailable, such that the \acp{ED} apply no precoding or power control, and the channels $\mathbf{h}_k, \,\forall k$, are known perfectly only at the \ac{AP}.

Given the above, each \ac{ED} holds two quantities to convey to the \ac{AP}.
The first is the data symbol $s_k \in \mathcal{S}$, drawn from a unit-energy digital constellation $\mathcal{S}$ with cardinality $M = |\mathcal{S}|$, which is to be detected individually at the \ac{AP}.
The second is the computing symbol $d_k \in \mathbb{R}$, obtained by pre-processing the local data $\ell_k \in \mathbb{R}$ of the $k$-th \ac{ED} as $d_k = \varphi_k(\ell_k)$, where $\varphi_k(\cdot): \mathbb{R} \to \mathbb{R}$ denotes the pre-processing function.
The pre-processing functions are assumed to normalize the computing data $\ell_k$ to zero mean and unit variance~\cite{Liu_TWC2020_Over,Zheng_TWC2023_Semi}, and the resulting $d_k$ are modeled as i.i.d. Gaussian, $i.e.$, $d_k \!\sim\! \mathcal{N}(0,1)$.

However, unlike the communications stream, the individual computing symbols are not of interest, and the \ac{AP} only aims to compute a target function $f(\cdot): \mathbb{R}^K \to \mathbb{R}$ of the local data, which follows the nomographic decomposition~\cite{Goldenbaum_TWC2015_Nomographic}, $i.e.$, \vspace{1ex}
\begin{equation}
f(\ell_1,\ldots,\ell_K) = \psi\Big(\!\textstyle\sum_{k=1}^{K} \varphi_k(\ell_k)\!\Big) = \psi\Big(\!\textstyle\sum_{k=1}^{K} d_k\!\Big) \in \mathbb{R},\!\!
\label{eq:target} \vspace{1ex}
\end{equation}
where $\psi(\cdot): \mathbb{R} \to \mathbb{R}$ denotes the post-processing function at the \ac{AP}, applied to the sum of the pre-processed symbols defined as $t \triangleq \sum_{k=1}^{K} d_k \in \mathbb{R}$.

It is well known that under appropriate choices of the pre- and post-processing functions, \eqref{eq:target} represents a wide range of functions, including sum, weighted mean, and log-sum-exp \cite{Goldenbaum_TWC2015_Nomographic}.
Therefore, an \ac{ICC} scheme must consider the computing and data symbols jointly, such that the \ac{AP} can detect the individual data symbols and compute \eqref{eq:target} efficiently.

% \section{Baseline ICC Schemes}
% \label{sec:baselines}

\newpage
Next, we formalize the two baseline \ac{ICC} schemes, which are illustrated in Fig. \ref{fig:schemes} with the proposed \ac{Q-ICC} scheme of Section \ref{sec:proposed}.
All schemes are compared under equal resources, namely the average transmit energy $E_s = \mathbb{E}[|x_k|^2]$ per \ac{ED} and channel use, of which a fraction $\alpha \in (0,1)$ is allocated to the computing stream, and the rates of $\log_2 M$ bits and one function value per \ac{ED} and channel use.
Unlike the information-theoretic time-sharing comparison of \cite{Frey_TIT2025_Simultaneous}, we provide the comparison at the symbol level at each \ac{ED}.
%, against an orthogonal baseline matched in all three resources.

\vspace{-1ex}
\subsection{Power-Domain ICC}

The majority of \ac{ICC} schemes in the literature can be described as \acf{PD}-\ac{ICC} \cite{Zheng_TWC2023_Semi,Mai_TWC2024_Integrated,Ranasinghe_TWC2026_Flexible}, where the real computing symbol $d_k^{\mathrm{PD}}$ is superposed onto the complex data symbol $s_k^{\mathrm{PD}}$ of a square $M$-\acs{QAM} constellation $\mathcal{S}^{\mathrm{PD}}$, such that the transmit symbol of the $k$-th \ac{ED} is given by
\begin{equation}
x_k^{\mathrm{PD}} = \sqrt{(1-\alpha) E_s}\, s_k^{\mathrm{PD}} + \sqrt{\alpha E_s}\, d_k^{\mathrm{PD}}  \in \mathbb{C}.
\label{eq:pd}
\vspace{-1ex}
\end{equation}

Based on this model, several receivers and transceiver optimizations have been developed, which detect the data symbols under the interference of the computing symbols, cancel them, and use the residual to estimate the sum in \eqref{eq:target} for \ac{OTAC}.
%, for example via linear beamforming with \ac{SIC} \cite{Zheng_TWC2023_Semi} or via \ac{GaBP} \cite{Ranasinghe_TWC2026_Flexible}.
%
% such that the two streams can be distinguished at the \ac{AP} only through the discreteness of the data symbols.
%
% The computing symbol $d_k^{\mathrm{PD}}$ and the in-phase data component $\mathrm{Re}\{s_k^{\mathrm{PD}}\}$ of each \ac{ED} occupy the same real dimension.
%
This \ac{NOMA}-like approach, however, is limited as the computing symbols are continuous-valued and Gaussian, unless quantized as in \cite{Razavikia_TCOM2024_Channelcomp}.
Therefore, they cannot be decided and cancelled, which leaves error floors in both streams.% as will be elaborated in Section \ref{sec:analysis}.

\vspace{-1ex}
\subsection{Time-Division ICC}

Next, we formalize \ac{TD}-\ac{ICC} as the orthogonal baseline, which dedicates two consecutive channel uses to the two functionalities, $i.e.$, the first channel use only carries the data symbols and the second only the computing symbols.
Therefore, \ac{TD}-\ac{ICC} is not truly an \textit{integrated} scheme, as the two functionalities are not co-designed, but it serves as an important interference-free baseline for the comparison.

To maintain the same data rate as \ac{PD}-\ac{ICC}, the data symbol of the first channel use must carry twice the number of bits, $i.e.$, $2\log_2 M$ bits, and similarly, the second channel use must perform two \ac{OTAC} function computations on its own.
%
%However, conventional \ac{OTAC} \cite{Sahin_COMST2023_Survey,Zhu_WCM2021_Over} schemes would result in a rate of only half a function computation per channel use, %
Therefore, we opt to employ the quadrature \ac{OTAC} (\acs{Q-OTAC}) \cite{Rou_ICASSP2026_Quadrature} scheme, which carries a computing symbol on each of the in-phase and quadrature components\footnotemark.

\footnotetext{Two functions can also be computed on the IQ components with transmit-side zero-forcing precoding that makes the effective channels real-valued \cite{Wen_TWC2024_Task}, which however requires \ac{CSIT} and is therefore not considered in this letter.}

Given the above, with the signal energies also scaled to an average of $E_s$ per channel use under the same power allocation $\alpha$, the transmit symbols of the $k$-th \ac{ED} respectively at the first and second channel uses are given by
\begin{subequations}
\label{eq:td_all}
\begin{align}
x_k^{\mathrm{TD},1} & = \sqrt{2(1-\alpha) E_s} \cdot {s}^\mathrm{TD}_k \in \mathbb{C}, \\[0.5ex]
x_k^{\mathrm{TD},2} & = \sqrt{\alpha E_s} \cdot \! \big(d_k^{\mathrm{TD,I}} + j \cdot d_k^{\mathrm{TD,Q}}\big) \in \mathbb{C},
\label{eq:td}
\end{align}
\end{subequations}
where ${s}^\mathrm{TD}_k \in \mathcal{S}^\mathrm{TD}$ is the symbol drawn from a unit-energy constellation $\mathcal{S}^\mathrm{TD} \subset \mathbb{C}$ with $|\mathcal{S}^\mathrm{TD}| = M^2$, $d_k^{\mathrm{TD,I}}, d_k^{\mathrm{TD,Q}} \in \mathbb{R}$ are the independent computing symbols of the two functions, and $j \triangleq \sqrt{-1}$ is the imaginary unit.

\section{Proposed Quadrature ICC}
\label{sec:proposed}

In this section, we present the proposed \ac{Q-ICC} transmit signal which encodes both communications and computing data into a single symbol, and a joint low-complexity receiver design for both communications symbol estimation and function computation, that exploits the structure of the in-phase and quadrature components and has no error floors.

\vspace{-0.5ex}
\subsection{Transmit Signal and Real-Valued Model}

The proposed \ac{Q-ICC} scheme assigns the data and computing symbols of each \ac{ED} to the in-phase and quadrature components of a single transmit symbol, respectively, $i.e.$,
\begin{equation}
x_k = \sqrt{(1-\alpha) E_s} \cdot s_k  + j\cdot\!\sqrt{\alpha E_s} \cdot d_k\in \mathbb{C},
\label{eq:qicc}
\end{equation}
where $s_k \in \mathcal{S}$ is the data symbol drawn from an $M$-ary \ac{PAM} constellation $\mathcal{S} \subset \mathbb{R}$ with unit average power, and $d_k \sim \mathcal{N}(0,1)$ is the computing symbol.
%
% From the above, $\mathbb{E}[|x_k|^2] = E_s$, and therefore \ac{Q-ICC} meets the resources of Section \ref{sec:baselines} in every channel use.
%
Substituting \eqref{eq:qicc} into \eqref{eq:rx} and stacking the real and imaginary parts yield the real-valued equivalent model given by
\begin{subequations}
\label{eq:real_all}
\begin{align}
\bm{y} & = \sqrt{(1-\alpha) E_s} \!\cdot\! \bm{A} \!\cdot\! \bm{s} + \!\sqrt{\alpha E_s} \!\cdot\! \bm{B} \!\cdot\! \bm{d}
+ \bm{w}
\label{eq:real} \\
& = \underbrace{\begin{bmatrix}
\vphantom{\Big(}
\sqrt{(1-\alpha) E_s}\bm{A}\vphantom{\Big)}, \!&\!\! \vphantom{\Big(}\sqrt{\alpha E_s}\bm{B}\vphantom{\Big)}
\end{bmatrix}}_{\bm{G} \in \mathbb{R}^{2N \times 2K}} \begin{bmatrix} \bm{s} \\ \bm{d} \end{bmatrix}
\hspace{0.8ex}+ \bm{w} \in \mathbb{R}^{2N \times 1},
\end{align}
\end{subequations}
where $\bm{y} \triangleq \left[ \mathrm{Re}\{\mathbf{y}\}^{\mathsf{T}}, \mathrm{Im}\{\mathbf{y}\}^{\mathsf{T}} \right]^\mathsf{T} \in \mathbb{R}^{2N \times 1}$ stacks the real and

\noindent imaginary parts of the received signal, $\bm{s} \triangleq [s_1,\ldots,s_K]^\mathsf{T} \in \mathcal{S}^{K \times 1}$ and $\bm{d} \triangleq [d_1,\ldots,d_K]^\mathsf{T} \in \mathbb{R}^{K \times 1}$ respectively are the vectors of the data and computing symbols, $\bm{w} \sim \mathcal{N}(\mathbf{0}, \lambda\mathbf{I})$ is the real-valued noise vector with $\lambda \triangleq \sigma_w^2/2$, and $\bm{A}$ and $\bm{B}$ are the real-valued channel matrices
\begin{align}
\bm{A} \!\triangleq\!
\begin{bmatrix} 
\mathrm{Re}\{\mathbf{H}\} \\ \mathrm{Im}\{\mathbf{H}\} 
\end{bmatrix} \!\in\! \mathbb{R}^{2N \times K}, 
\!\quad\!
\bm{B} \!\triangleq\!
\begin{bmatrix} -\mathrm{Im}\{\mathbf{H}\} \\ \phantom{-}\mathrm{Re}\{\mathbf{H}\} 
\end{bmatrix} 
\!\in\! \mathbb{R}^{2N \times K}. \label{eq:HIHQ}
\end{align}

From \eqref{eq:real}, it can be seen that the data and computing symbols of the $k$-th \ac{ED} reach the \ac{AP} through the $k$-th columns of $\bm{A}$ and $\bm{B}$ respectively, which are orthogonal.
The two streams are hence coupled only across \acp{ED}, and $\bm{G}$ has full column rank whenever $\mathbf{H}$ does, such that the $2N$ real receive dimensions separate all $2K$ real streams for $N \geq K$.

\vspace{-1ex}
\subsection{Proposed Soft-IC WL-MMSE Receiver for Q-ICC}

Given the above reformulation, we design a receiver for the \ac{Q-ICC} scheme enabling joint data estimation and function value estimation, composed of the following three stages: 

\subsubsection{Data detection}

First, the linear \ac{MMSE} estimate of the data symbols in \eqref{eq:real} is obtained treating the computing symbols as interference\footnote{This is equivalent to the \ac{WL}-\ac{MMSE} estimation in the complex domain.}, following
\begin{equation}
\tilde{\bm{s}} = [\tilde{s}_1, \ldots, \tilde{s}_K]^\mathsf{T} = \bm{W} \!\cdot \bm{y} \in \mathbb{R}^{K \times 1}, \label{eq:lmmse}
\end{equation}
where $\bm{W} \!=\! \sqrt{(1-\alpha) E_s} \cdot \bm{A}^\mathsf{T}\big(\bm{G}\bm{G}^\mathsf{T} + \lambda\mathbf{I}_{2N}\big)^{\!-1} \in \mathbb{R}^{K \times 2N}$ is the \ac{MMSE} equalizer, with the identity matrix $\mathbf{I}_{2N} \in \mathbb{R}^{2N \times 2N}$.

\vspace{1ex}
\subsubsection{Soft data decision}

From the above, the unbiased soft estimate $z_k \in \mathbb{R}$ of the $k$-th data symbol and the effective noise variances $\nu_k \in \mathbb{R}$ are given by
\begin{equation}
z_k = \frac{\tilde{s}_k}{1 - e_k} \in \mathbb{R}, \quad
\nu_k = \frac{e_k}{1 - e_k} \in \mathbb{R},
\label{eq:unbiased}
\end{equation}
where $e_k = 1 - \sqrt{(1-\alpha) E_s} \cdot \big[\bm{W} \!\cdot \!\bm{A}\big]_{k,k} \in \mathbb{R}$, with $[\,\cdot\,]_{k,k}$ denoting the matrix element at the $k$-th row and $k$-th column.
Then, treating the effective noise of $z_k$ as Gaussian, the posterior probability of $s_k$ is $p_k(s) \propto \exp\!\big(\!-(z_k - s)^2/(2\nu_k)\big)$, with $s \in \mathcal{S}$, from which the posterior mean $m_k \in \mathbb{R}$ and variance $v_k \in \mathbb{R}$ are obtained as
\begin{equation}
m_k = \mathbb{E}_{p_k}\!\big[s\big], \quad v_k = \mathbb{E}_{p_k}\!\big[s^2\big] - m_k^2.
\label{eq:posterior}
\end{equation}

\subsubsection{Cancellation and function combining}

Finally, the soft data estimates are cancelled from $\bm{y}$ based on the posterior means $\bm{m} \triangleq [m_1,\ldots,m_K]^\mathsf{T} \in \mathbb{R}^{K \times 1}$, as
\begin{equation}
\bar{\bm{y}} = \bm{y} - \sqrt{(1-\alpha) E_s} \cdot \bm{A} \cdot \bm{m} \in \mathbb{R}^{2N \times 1}, 
\label{eq:softsic}
\end{equation}
to which the \ac{MMSE} combiner $\bm{u} \in \mathbb{R}^{2N \times 1}$ is applied to obtain the target sum estimate $\hat{t}$ and the \ac{OTAC} function of \eqref{eq:target}, via
\begin{equation}
\hat{f}(\ell_1,\ldots,\ell_K) = \psi\big( \underbrace{\bm{u}^{\mathsf{T}} \!\cdot \bar{\bm{y}}}_{\triangleq\;\! \hat{t} \,\in \,\mathbb{R}} \big) \in \mathbb{R},
\label{eq:f_hat}
\vspace{-1.5ex}
\end{equation}
with \vspace{-1.5ex}
\begin{equation}
\bm{u} = \overbrace{\sqrt{\alpha E_s} \cdot \big(\bm{G}\bm{V}\!\bm{G}^\mathsf{T} + \lambda\mathbf{I}_{2N}\big)^{\!-1} \!\cdot \bm{B}}^{\triangleq \bm{M} \in \mathbb{R}^{2N \times K}} \cdot \;\! \mathbf{1}_K \in \mathbb{R}^{2N \times 1}, \label{eq:u}
\end{equation}
where $\bm{V} \triangleq \mathrm{diag}(v_1,\ldots,v_K,1,\ldots,1) \in \mathbb{R}^{2K \times 2K}$ is the covariance of the residual symbol vector $[(\bm{s}-\bm{m})^\mathsf{T}, \bm{d}^\mathsf{T}]^\mathsf{T}$, and $\mathbf{1}_K \in \mathbb{R}^{K \times 1}$ is the all-ones vector.

\begin{algorithm}[b]
\caption{Proposed \ac{Q-ICC} Receiver}
\label{alg:rx}
% \setlength{\parindent}{0pt}%
% \hangindent=1.2em\hangafter=1 \textbf{Inputs:} Received signal $\bm{y}$, channel matrices $\bm{A}$, $\bm{B}$, power allocation $\alpha$, symbol energy $E_s$, noise variance $\sigma_2$, and data constellation $\mathcal{S}$.\par
% \hangindent=1.2em\hangafter=1 \textbf{Outputs:} \ac{ED} data symbol estimates $\hat{s}_1,\ldots,\hat{s}_K$ and \ac{OTAC} function value estimate $\hat{f}$.\par
% \vspace{0.4ex}\hrule\vspace{0.5ex}
\begin{algorithmic}[1]
\State Compute the \ac{MMSE} estimate $\tilde{\bm{s}}$ via \eqref{eq:lmmse};
\State Compute $z_k, \nu_k$ via \eqref{eq:unbiased} and $m_k, v_k$ via \eqref{eq:posterior}, $\forall k$;
\State Cancel $\bm{m}$ and compute $\hat{f}$ via \eqref{eq:softsic}--\eqref{eq:u};
\State Decide $\hat{s}_k$ as the point of $\mathcal{S}$ closest to $z_k$, $\forall k$.
\end{algorithmic}
\vspace{0.3ex}\hrule\vspace{0.5ex}
{\setlength{\parindent}{0pt}\hangindent=1.2em\hangafter=1 \textbf{Outputs:} $\circ$ \ac{ED} data symbol estimates $\hat{s}_1,\ldots,\hat{s}_K$, \\  \vphantom{x} \hspace{5.1ex} $\circ$ \ac{OTAC} function value estimate $\hat{f}$.\par}
\end{algorithm}

% The combiner in \eqref{eq:u} becomes the joint \ac{WL}-\ac{MMSE} combiner of the sum when the data are unreliable ($\bm{m} \to \mathbf{0}$, $v_k \to 1$), which is the \ac{Q-OTAC} combiner of \cite{Rou_ICASSP2026_Quadrature} at $\alpha = 1/2$, and the \ac{WL}-\ac{MMSE} combiner of a data-free real-valued \ac{OTAC} signal when they are reliable ($\bm{m} \to \bm{s}$, $v_k \to 0$).
% %
% The filter $\bm{W}$ in \eqref{eq:lmmse} shares the inverse of \eqref{eq:u} with $\bm{V} = \mathbf{I}_{2K}$ and depends only on $\mathbf{H}$.

\vspace{0.5ex}
The complete receiver structure, including the hard decisions of the symbols $\hat{s}_k, \forall k$, is summarized in Algorithm \ref{alg:rx} below.
Within a coherence block, the matrix inverse in \eqref{eq:lmmse} depends only on $\mathbf{H}$ and is computed once, while $\bm{M}$ in \eqref{eq:u}, which only varies with $v_k$, is refreshed in each channel use 
%
% from its value at $\bm{V} = \mathbf{I}_{2K}$ 
%
by a rank-$K$ update that reuses $\bm{W}$, such that each subsequent channel use requires only the solution of a $K \times K$ linear system instead of a $2N \times 2N$ inversion.
\vspace{-1ex}

\section{Performance Analysis}
\label{sec:analysis}

In this section, we analyze the proposed \ac{Q-ICC} scheme against the two baselines of Section \ref{sec:system_model}.
First, we show that \ac{Q-ICC} (without interference cancellation) is statistically equivalent to the orthogonal \ac{TD}-\ac{ICC} baseline in both the communications and computing streams, exactly at $\alpha = 0.5$ and at high \ac{SNR} otherwise, such that integrating the two functionalities into a single channel use incurs no loss.
Then, we show the closed-form gain of the enabled \ac{soft-IC} in the computing stream, and highlight that \ac{PD}-\ac{ICC}, although also designed with interference cancellation, exhibits irreducible error floors in both streams under any receiver.

\vspace{-1ex}
\subsection{Equivalence to the Orthogonal Baseline without Soft-IC}
\label{sec:equiv}

At $\alpha = 0.5$, the effective channel in \eqref{eq:real_all} becomes $\bm{G} = \sqrt{E_s/2}\,[\bm{A}, \bm{B}]$, which is also that of both channel uses of \ac{TD}-\ac{ICC} in \eqref{eq:td_all}, with $\sqrt{2}\big(\mathrm{Re}\{s_k^{\mathrm{TD}}\}, \mathrm{Im}\{s_k^{\mathrm{TD}}\}\big)$ and $\big(d_k^{\mathrm{TD,I}}, d_k^{\mathrm{TD,Q}}\big)$ in place of $(s_k, d_k)$.
Since all unknowns are uncorrelated with unit variance, the \ac{MMSE} equalizer and combiner $\bm{W}$ and $\bm{u}$ respectively in \eqref{eq:lmmse} and \eqref{eq:u} at $\bm{V} = \mathbf{I}_{2K}$, coincide with the \ac{MMSE} estimators of \ac{TD}-\ac{ICC}.
Hence, each $M$-ary \ac{PAM} data symbol of \ac{Q-ICC} attains the post-detection \ac{SINR} of one quadrature component of the $M^2$-ary \acs{QAM} data use, while the computing stream without cancellation attains the \ac{MSE} of \ac{Q-OTAC} \cite{Rou_ICASSP2026_Quadrature}.

For $\alpha \neq 0.5$ and $N \geq K$, the same equivalence holds at high \ac{SNR}, where the \ac{MMSE} filters tend to zero-forcing.
In particular, with $\mathbf{R} \!\triangleq\! \mathbf{H}^\mathsf{H}\mathbf{H} \!\in\! \mathbb{C}^{K \times K}$, $(1\!-\!\alpha) \tfrac{E_s \nu_k}{\lambda} \to [\mathbf{R}^{-1}]_{k,k}$, which yields the data diversity order $N - K + 1$, while the computing \ac{MSE} of the sum tends to $\tfrac{\lambda}{\alpha E_s}\mathbf{1}_K^\mathsf{T}\mathrm{Re}\{\mathbf{R}^{-1}\}\mathbf{1}_K$ in both schemes, since the zero-forcing error covariance of the computing symbols is $\tfrac{\lambda}{\alpha E_s}\mathrm{Re}\{\mathbf{R}^{-1}\}$.

\vspace{-1ex}
\subsection{Cancellation Gain of Q-ICC}
\label{sec:gain}

With correct data decisions, $i.e.$, $\bm{m} = \bm{s}$ and $v_k = 0$, the residual in \eqref{eq:softsic} becomes the data-free \ac{OTAC} signal $\bar{\bm{y}} = \sqrt{\alpha E_s}\,\bm{B}\bm{d} + \bm{w}$.
Then, at high \ac{SNR}, where the \ac{MMSE} combiner tends to zero-forcing, the \ac{MSE} of the sum is reduced from $\tfrac{\lambda}{\alpha E_s}\mathbf{1}_K^\mathsf{T}\mathrm{Re}\{\mathbf{R}^{-1}\}\mathbf{1}_K$ to $\tfrac{\lambda}{\alpha E_s}\mathbf{1}_K^\mathsf{T}(\mathrm{Re}\{\mathbf{R}\})^{-1}\mathbf{1}_K$, since the combiner no longer needs to suppress the data stream received through $\bm{A}$.

For i.i.d. circularly symmetric complex Gaussian entries of $\mathbf{H}$, its Gram matrix $\mathbf{R}$ and $\mathrm{Re}\{\mathbf{R}\}$ are complex and real Wishart matrices with $N$ and $2N$ degrees of freedom.
Therefore, their inverses have expectations proportional to $\frac{1}{N-K}$ and $\frac{2}{2N-K-1}$, respectively, which yields the asymptotic cancellation gain in the average computing \ac{MSE} given by
\begin{equation}
\rho = \frac{2N - K - 1}{2(N - K)}, \quad \text{for } N > K,
\label{eq:rho}
\end{equation}
which is independent of the power allocation $\alpha$ and stems from the discreteness of the data stream.

% This asymptotic gain $\rho$ does not depend on the power allocation $\alpha$, amounts to $2.9$\,dB at $N = 1.5K$ and $1.7$\,dB at $N = 2K$ for $K = 20$, and grows without bound as $N \to K$.
% %
% It stems from the discreteness of the data stream, which allows its cancellation, and is therefore unavailable to \ac{Q-OTAC}, whose two streams are both continuous-valued.
% %
% At lower \ac{SNR}, the posterior variances $v_k$ in $\mathbf{\Lambda}$ weight the cancellation by the reliability of each data decision, such that the gain decreases smoothly to zero as the decisions become unreliable.

\vspace{-1ex}
\subsection{Error Floors of PD-ICC}
\label{sec:pdfloors}

Finally, we consider a genie \ac{AP} that observes the transmit symbol of each \ac{ED} of \ac{PD}-\ac{ICC} without noise or inter-\ac{ED} interference, to highlight its error floors.

Even under this idealized assumption, each $d_k^{\mathrm{PD}}$ is observed through $\sqrt{\alpha E_s}\big(d_k^{\mathrm{PD}} \!+\! \sqrt{\gamma}\,b_k\big)$, with the unit-power in-phase data component $b_k \triangleq \sqrt{2}\,\mathrm{Re}\{s_k^{\mathrm{PD}}\}$ and $\gamma \triangleq \tfrac{1-\alpha}{2\alpha}$, such that neither stream can be recovered exactly, which yields the floors respectively for the computing and communication streams as \vspace{-3ex}
\begin{subequations}
\begin{align}
\mathrm{NMSE}^{\mathrm{PD}} &\geq \gamma \cdot \mathrm{MMSE}(b_k; \gamma), \label{eq:pdfloor}\\
\mathrm{BER}^{\mathrm{PD}} &\geq \tfrac{1}{2} \cdot \mathrm{BER}(b_k; \gamma), \label{eq:pdber} \\[-3.5ex] \nonumber
\end{align}
\end{subequations}
where $\mathrm{MMSE}(b_k; \gamma)$ and $\mathrm{BER}(b_k; \gamma)$ are the \ac{MMSE} and the \ac{BER} of the $\sqrt{M}$-ary \ac{PAM} symbol $b_k$ at the \ac{SIR} $\gamma$, respectively, with the factor $\tfrac{1}{2}$ arising from the quadrature component, which is free of the computing interference.
The former reduces to $\tfrac{1}{1+\gamma}$ for linear estimators, $i.e.$, $\mathrm{NMSE}^{\mathrm{PD}}_{\mathrm{lin}} \geq \tfrac{1-\alpha}{1+\alpha}$, while the latter becomes $Q(\sqrt{\gamma})$ for \ac{QPSK}, with the Gaussian tail distribution function $Q(\cdot)$.
%
%In \ac{Q-ICC}, by contrast, the full column rank of $\bm{G}$ removes both floors for $N \geq K$.

\vspace{-1ex}
\section{Numerical Results}
\label{sec:results}

In this section, the proposed \ac{Q-ICC} scheme is compared via simulation\rev{} against the \ac{PD}-\ac{ICC} and \ac{TD}-\ac{ICC} baselines, for $K = 20$ single-antenna \acp{ED} and $N = 30$ \ac{AP} antennas.
A rate of two data bits per \ac{ED} and one function per channel use is employed, which requires $4$-\ac{PAM}, \ac{QPSK} and $16$-\acs{QAM}, respectively.
The power split is $\alpha = 0.5$ for \ac{Q-ICC} and \ac{TD}-\ac{ICC} unless stated otherwise, and $\alpha \in \{0.03, 0.1, 0.3\}$ for \ac{PD}-\ac{ICC}.
The entries of $\mathbf{H}$ are i.i.d. $\mathcal{CN}(0, \tfrac{1}{NK})$, and the \ac{SNR} is $E_s/(N\sigma_w^2)$ with $E_s = 1$.

For \ac{OTAC}, the summation function is considered without loss of generality, since the computing accuracy is measured before $\psi(\cdot)$, by the \ac{NMSE} $\mathbb{E}[|\hat{t} - t|^2]/K$ of the estimate $\hat{t}$ of the sum $t$ of the pre-processed symbols in \eqref{eq:target}.
All schemes employ the \ac{MMSE}-based receivers of their signal model, namely that of Section~\ref{sec:proposed} for \ac{Q-ICC}, \ac{WL}-\ac{MMSE} detection with \ac{soft-IC} for \ac{PD}-\ac{ICC}~\cite{Zheng_TWC2023_Semi}, and linear \ac{MMSE} detection and the \ac{Q-OTAC} combiner~\cite{Rou_ICASSP2026_Quadrature} in the data and computing uses for \ac{TD}-\ac{ICC}.

\begin{figure}[t]
\centering
\includegraphics[width=\columnwidth]{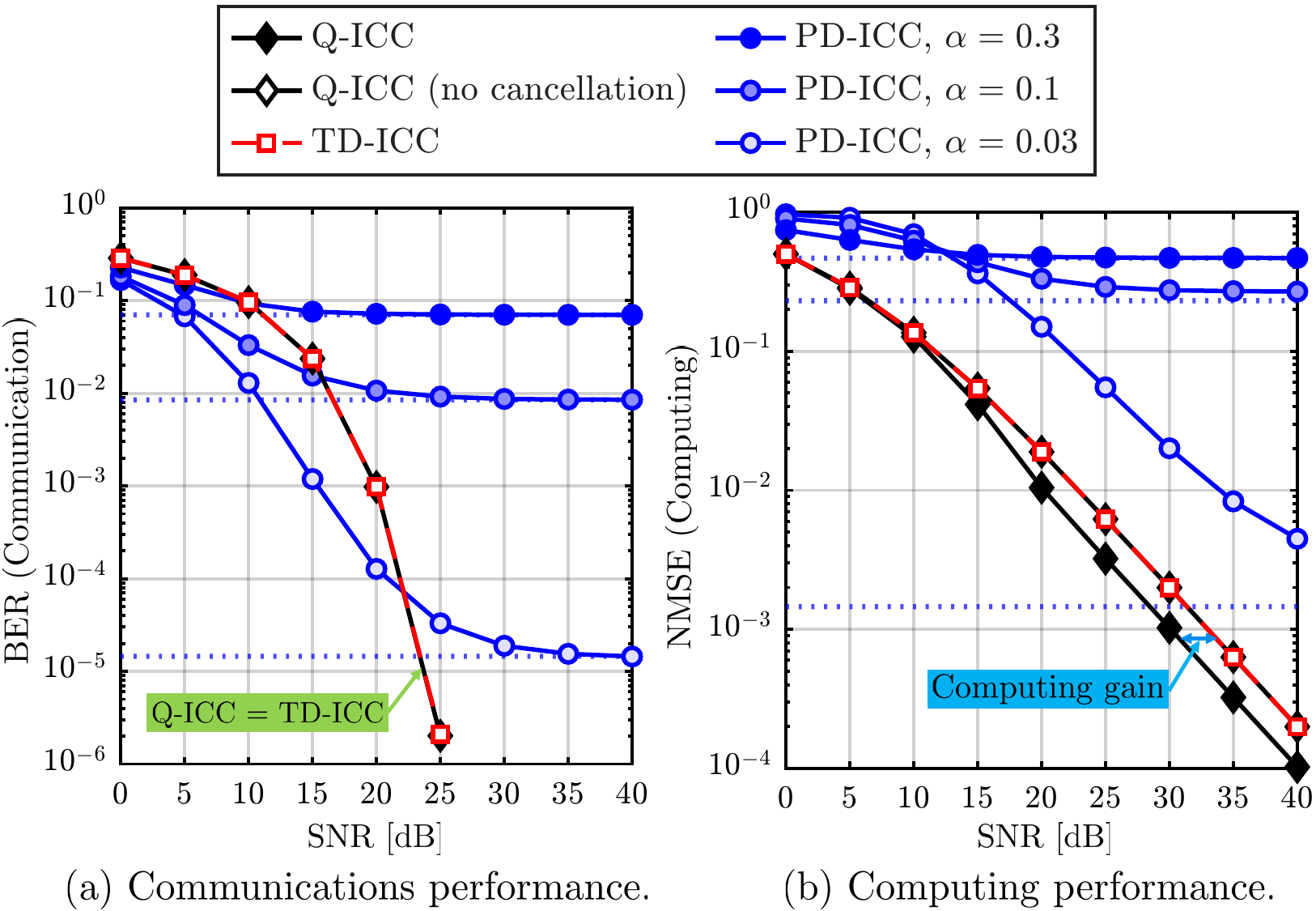}
\vspace{-3.5ex}
\caption{Performance of \ac{Q-ICC}, \ac{PD}-\ac{ICC} and \ac{TD}-\ac{ICC} with $N = 30$, $K = 20$, at a rate of two bits per \ac{ED} and one function computation per channel use.}
\label{fig:snr_nmse}
\vspace{-1.5ex}
\end{figure}

First, Fig. \ref{fig:snr_nmse} compares the \ac{ICC} performance of the different schemes, which confirms the equivalence of the orthogonal \ac{TD}-\ac{ICC} and the \ac{Q-ICC} scheme without interference cancellation of Section~\ref{sec:equiv}, the cancellation gain in the computing stream of \ac{Q-ICC}, and the error floors of \ac{PD}-\ac{ICC}.

Namely, the data stream of \ac{Q-ICC} matches the \ac{BER} of the $16$-\acs{QAM} data use of \ac{TD}-\ac{ICC} with the diversity order $N-K+1$, and without cancellation, the computing \ac{NMSE} of \ac{Q-ICC} coincides with that of \ac{TD}-\ac{ICC}, as derived in Section~\ref{sec:equiv}.
With cancellation, the \ac{NMSE} of \ac{Q-ICC} decreases without a floor and improves on \ac{TD}-\ac{ICC} by $2.6$\,dB at $20$\,dB and by $2.9$\,dB at $40$\,dB, where the latter matches the asymptotic cancellation gain of \eqref{eq:rho}, $\rho = 39/20$ ($2.9$\,dB) for $N = 30$ and $K = 20$.

By contrast, both streams of \ac{PD}-\ac{ICC} saturate on, or above, the floors of \eqref{eq:pdfloor} and \eqref{eq:pdber}, shown as dotted lines in Fig.~\ref{fig:snr_nmse}.
With the small computing share $\alpha = 0.03$, the \ac{NMSE} of \ac{PD}-\ac{ICC} remains more than an order of magnitude above that of \ac{Q-ICC} at high \ac{SNR}, since, although both floors of \eqref{eq:pdfloor} and \eqref{eq:pdber} vanish as $\alpha \to 0$, the computing stream retains only the energy $\alpha E_s$, such that, even under perfect cancellation, its \ac{NMSE} is $0.5/\alpha$ times that of \ac{Q-ICC}.

At low to moderate \ac{SNR}, however, \ac{PD}-\ac{ICC} with small $\alpha$ attains the lowest \ac{BER}, since it gives nearly all energy to the more power-efficient \ac{QPSK}.
The latter is the price of confining the data of \ac{Q-ICC} to one quadrature component, which favors \ac{PD}-\ac{ICC} only if its higher computing \ac{NMSE} is acceptable.

\begin{figure}[h]
\centering
\includegraphics[width=1\columnwidth]{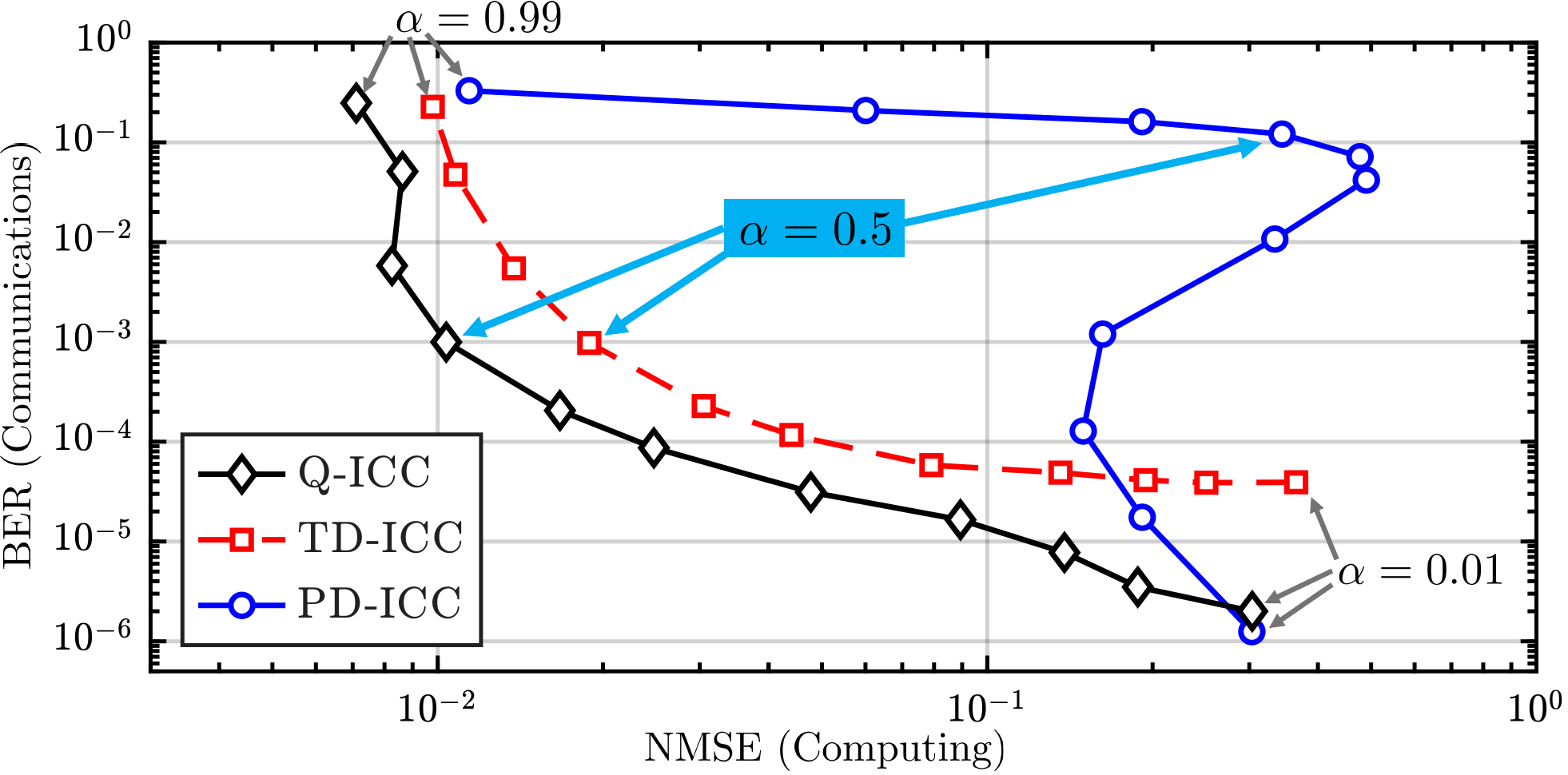}
\vspace{-3ex}
\caption{Trade-off between the \ac{BER} and the computing \ac{NMSE} at an \ac{SNR} of $20$\,dB with $N = 30$ and $K = 20$, as the power split varies over $\alpha \in [0.01, 0.99]$ (\ac{BER} increasing with $\alpha$, bottom left best for both functionalities).}
\label{fig:frontier}

\vspace{2ex}

\includegraphics[width=1\columnwidth]{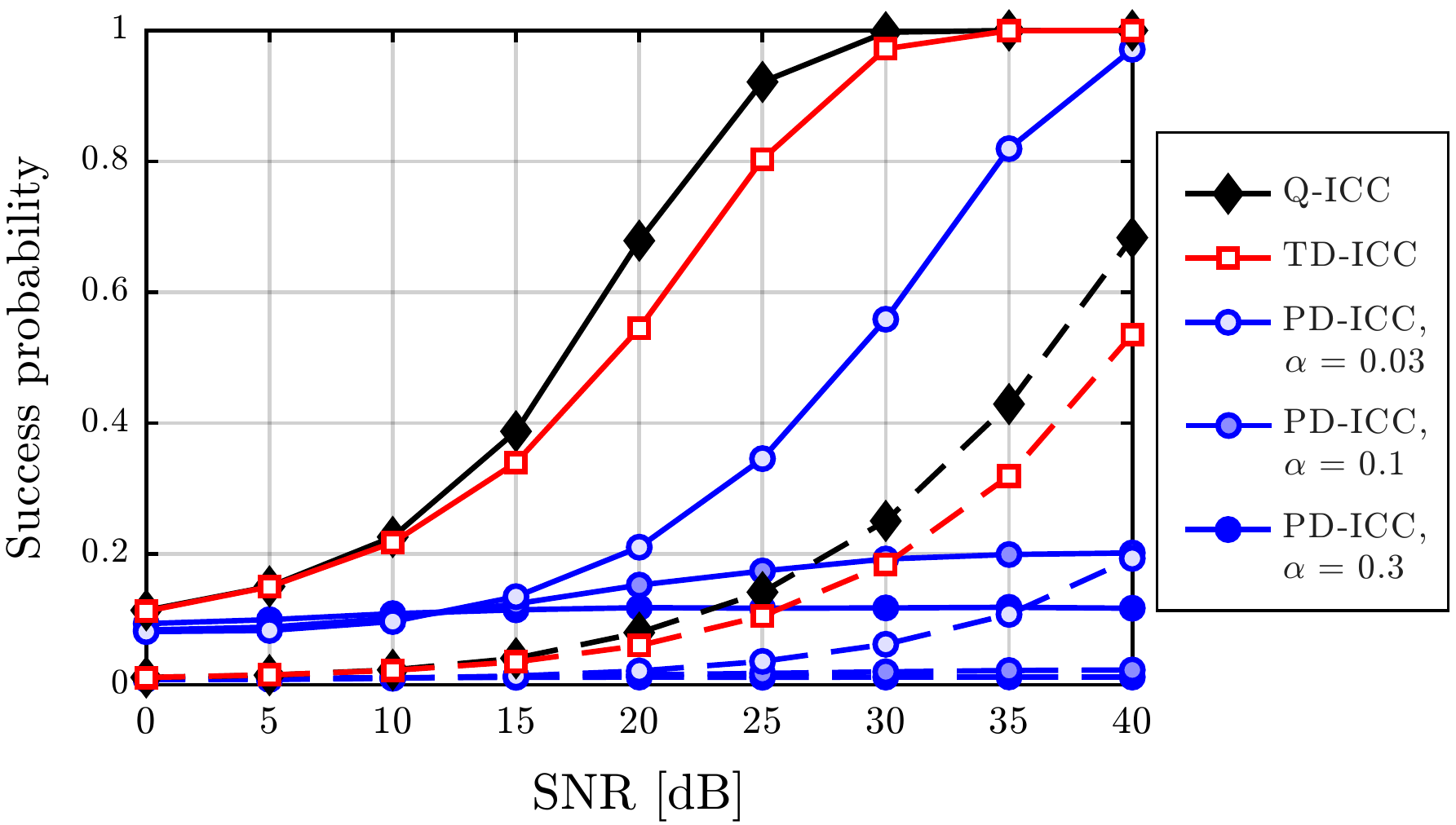}
\vspace{-3ex}
\caption{Computing success probability for $\epsilon = 10^{-2}$ (solid) and $\epsilon = 10^{-4}$ (dashed), with $N = 30$, $K = 20$.}
\label{fig:goodput}
\end{figure}

Since each \ac{ICC} scheme can favor one functionality through its power allocation $\alpha$, Fig. \ref{fig:frontier} compares the trade-off frontier at $20$\,dB.
\ac{Q-ICC} with \ac{soft-IC} achieves a lower \ac{NMSE} than \ac{TD}-\ac{ICC} at every power split, by up to $2.6$\,dB, at an equal or lower \ac{BER} for $\alpha \leq 0.5$, beyond which its data stream sees the stronger computing interference.

The \ac{NMSE} of \ac{Q-ICC} saturates for large $\alpha$, as the less reliable data decisions leave a residual interference after \ac{soft-IC}.
On the other hand, \ac{PD}-\ac{ICC} approaches the \ac{NMSE} of the other schemes, but only when its data stream is lost, and can also reach a low \ac{BER} only with the smallest computing shares, at the cost of large \ac{NMSE}.

Finally, Fig. \ref{fig:goodput} shows the computing success probability, defined as \vspace{0.5ex}
\begin{equation}
P_{\mathrm{s}}(\epsilon) \triangleq \Pr\left\{\frac{|\hat{t} - t|^2}{K} \leq \epsilon\right\},
\label{eq:psucc}
\end{equation}
namely the probability that the normalized squared error of a computed function value does not exceed the target $\epsilon$.

The proposed \ac{Q-ICC} with \ac{soft-IC} attains the highest success probability under both evaluated thresholds $\epsilon = \{10^{-2},10^{-4}\}$, matched by \ac{TD}-\ac{ICC} only at low \ac{SNR}, while \ac{PD}-\ac{ICC} requires a much higher \ac{SNR} with $\alpha = 0.03$ and saturates well below one with $\alpha \geq 0.1$.
Before saturation, the lead of \ac{Q-ICC} over \ac{TD}-\ac{ICC} grows with the \ac{SNR} toward $\rho$ of \eqref{eq:rho}, showing the gain on each function value.

\section{Conclusion}

We proposed \ac{Q-ICC}, which carries the data and computing symbols of each \ac{ED} on the in-phase and quadrature components of a single symbol, with a low-complexity \ac{WL}-\ac{MMSE} receiver with \ac{soft-IC}.
At equal energy, data rate and computation rate, \ac{Q-ICC} is free of the error floors of \ac{PD}-\ac{ICC} and, at $\alpha = 0.5$, attains the data performance of \ac{TD}-\ac{ICC} with a computing gain of up to $2.9$\,dB for $N = 30$, $K = 20$.
Future work will address phase impairments, channel coding and fundamental performance bounds.

\newpage

\vspace{-2.75ex}
\bibliographystyle{IEEEtran}
\bibliography{refs_qicc_letter}

@IEEEtranBSTCTL{IEEEexample:BSTcontrol,
  CTLuse_forced_etal       = "yes",
  CTLmax_names_forced_etal = "3",
  CTLnames_show_etal       = "1",
}

@string{TWC   = {IEEE Trans. Wireless Commun.}}

@string{TCOM  = {IEEE Trans. Commun.}}

@string{TIT   = {IEEE Trans. Inf. Theory}}

@string{COMST = {IEEE Commun. Surveys Tuts.}}

@string{WCM   = {IEEE Wireless Commun.}}

@inproceedings{Rou_ICASSP2026_Quadrature,
  title         = {{Quadrature Over-the-Air-Computing for Multimodal Dual-Stream Signal Processing}},
  author        = {Hyeon Seok Rou and Kengo Ando and Giuseppe Thadeu Freitas de Abreu and Gonz{\'a}lez G., David},
  year          = {2026},
  booktitle     = {Proc. IEEE ICASSP},
  doi           = {10.1109/icassp55912.2026.11465041},
  eprint        = {2507.00508},
  archivePrefix = {arXiv},
}

@article{Ranasinghe_TWC2026_Flexible,
  title         = {{A Flexible Design Framework for Integrated Communication and Computing Receivers}},
  author        = {Kuranage Roche Rayan Ranasinghe and Kengo Ando and Hyeon Seok Rou and Giuseppe Thadeu Freitas de Abreu and Takumi Takahashi and Di Renzo, Marco and Gonz{\'a}lez G., David},
  year          = {2026},
  journal       = TWC,
  volume        = {25},
  pages         = {12358--12375},
  doi           = {10.1109/twc.2026.3660841},
}

@article{Zheng_TWC2023_Semi,
  title         = {{Semi-Federated Learning: Convergence Analysis and Optimization of a Hybrid Learning Framework}},
  author        = {Jingheng Zheng and Wanli Ni and Hui Tian and Deniz G{\"u}nd{\"u}z and Tony Q. S. Quek and Zhu Han},
  year          = {2023},
  journal       = TWC,
  volume        = {22},
  number        = {12},
  pages         = {9438--9456},
  doi           = {10.1109/twc.2023.3270908},
  eprint        = {2310.02559},
  archivePrefix = {arXiv},
}

@article{Sahin_COMST2023_Survey,
  title         = {{A Survey on Over-the-Air Computation}},
  author        = {Alphan {\c{S}}ahin and Rui Yang},
  year          = {2023},
  journal       = COMST,
  volume        = {25},
  number        = {3},
  pages         = {1877--1908},
  doi           = {10.1109/comst.2023.3264649},
}

@article{Liu_TWC2020_Over,
  title         = {{Over-the-Air Computation Systems: Optimization, Analysis and Scaling Laws}},
  author        = {Wanchun Liu and Xin Zang and Yonghui Li and Branka Vucetic},
  year          = {2020},
  journal       = TWC,
  volume        = {19},
  number        = {8},
  doi           = {10.1109/twc.2020.2993703},
}

@article{Wen_TWC2024_Task,
  title         = {{Task-Oriented Over-the-Air Computation for Multi-Device Edge AI}},
  author        = {Dingzhu Wen and Xiang Jiao and Peixi Liu and Guangxu Zhu and Yuanming Shi and Kaibin Huang},
  year          = {2024},
  journal       = TWC,
  volume        = {23},
  number        = {3},
  doi           = {10.1109/twc.2023.3294703},
  eprint        = {2211.01255},
  archivePrefix = {arXiv},
}

@article{Zhu_WCM2021_Over,
  title         = {{Over-the-Air Computing for Wireless Data Aggregation in Massive IoT}},
  author        = {Guangxu Zhu and Jie Xu and Kaibin Huang and Shuguang Cui},
  year          = {2021},
  journal       = WCM,
  volume        = {28},
  number        = {4},
  pages         = {57--65},
  doi           = {10.1109/mwc.011.2000467},
}

@techreport{ETSI_GRISC005-2026_Integration,
  title         = {{Integration of Computing with ISAC}},
  author        = {{ETSI}},
  year          = {2026},
  type          = {Group Report},
  number        = {ETSI GR ISC 005 V1.1.1},
  month         = {Oct.},
  institution   = {ETSI ISG ISAC},
}

@article{Mai_TWC2024_Integrated,
  title   = {{Integrated Over-the-Air Computation and Non-Orthogonal Multiple Access Communication in Wireless Uplink Systems}},
  author  = {Lifeng Mai and others},
  year    = {2024},
  journal = TWC,
  volume  = {23},
  number  = {9},
  pages   = {11433--11443},
  doi     = {10.1109/twc.2024.3382168},
}

@article{Goldenbaum_TWC2015_Nomographic,
  title   = {{Nomographic Functions: Efficient Computation in Clustered Gaussian Sensor Networks}},
  author  = {Mario Goldenbaum and Holger Boche and S{\l}awomir Sta{\'n}czak},
  year    = {2015},
  journal = TWC,
  volume  = {14},
  number  = {4},
  pages   = {2093--2105},
  doi     = {10.1109/twc.2014.2380317},
}

@inproceedings{Ranasinghe_arXiv2025_Dirty,
  title         = {{Computing on Dirty Paper: Interference-Free Integrated Communication and Computing}},
  author        = {Kuranage Roche Rayan Ranasinghe and Giuseppe Thadeu Freitas de Abreu and Gonz{\'a}lez G., David and Carlo Fischione},
  year          = {2026},
  booktitle     = {Proc. IEEE SPAWC},
}

@article{Liu_COMST2026_Integrated,
  title         = {{Integrated Sensing and Edge AI: Realizing Intelligent Perception in 6G}},
  author        = {Zhiyan Liu and Xu Chen and Hai Wu and Zhanwei Wang and Xianhao Chen and Dusit Niyato and Kaibin Huang},
  year          = {2026},
  journal       = COMST,
  volume        = {28},
  doi           = {10.1109/comst.2025.3592989},
}

@techreport{ITUR_M2160-2023_Framework,
  title         = {{Framework and overall objectives of the future development of IMT for 2030 \& beyond}},
  author        = {{ITU-R}},
  year          = {2023},
  type          = {Recommendation},
  number        = {ITU-R M.2160-0},
  month         = {Nov.},
}

@article{Frey_TIT2025_Simultaneous,
  title         = {{Simultaneous Computation and Communication Over MAC}},
  author        = {Matthias Frey and Igor Bjelakovi{\'c} and Michael C. Gastpar and Jingge Zhu},
  year          = {2025},
  journal       = TIT,
  volume        = {71},
  number        = {5},
  pages         = {3644--3665},
  doi           = {10.1109/tit.2025.3542673},
  eprint        = {2401.16751},
  archivePrefix = {arXiv},
}

@article{Razavikia_TCOM2024_Channelcomp,
  title         = {{ChannelComp: A General Method for Computation by Communications}},
  author        = {Saeed Razavikia and Barros da Silva, Jos{\'e} Mairton and Carlo Fischione},
  year          = {2024},
  journal       = TCOM,
  volume        = {72},
  number        = {2},
  pages         = {692--706},
  doi           = {10.1109/tcomm.2023.3324999},
  eprint        = {2310.06532},
  archivePrefix = {arXiv},
}

\end{document}